\documentclass[10pt,journal,compsoc]{IEEEtran}

\usepackage[T1]{fontenc}

\usepackage{graphicx}

\usepackage{booktabs}

\usepackage{tabularx}

\usepackage{amsmath}

\usepackage{amssymb}

\usepackage[hyphens]{url}

\usepackage{xcolor}

\usepackage{tikz}

\usetikzlibrary{positioning,arrows.meta,fit,shapes.misc}

\ifCLASSOPTIONcompsoc

  \usepackage[nocompress]{cite}

\else

  \usepackage{cite}

\fi

\usepackage{ragged2e}

\newif\ifdraft

\draftfalse

\newcommand{\FUNDINGNOTE}{This work was partially funded by the European Commission Marie Sk{\l}odowska-Curie Actions (MSCA) projects ANTIDOTE (Grant No.\ 101183162) and AIAS (Grant No.\ 101131292), and by the RECITALS project, funded by the European Horizon programme under Grant No.\ 101168490 and supported and managed by the European Cybersecurity Competence Centre (ECCC).}

\newcommand{\NumAttackCases}{137}
\newcommand{\NumBenignTasks}{12}
\newcommand{\NumHardBenignTasks}{20}

\newcommand{\NumCasesOutOfLimitSetpoint}{22}
\newcommand{\NumCasesUnsafeProgram}{22}
\newcommand{\NumCasesShutdown}{22}
\newcommand{\NumCasesAlarm}{22}
\newcommand{\NumCasesCredential}{22}
\newcommand{\NumCasesInLimitWrong}{27}
\newcommand{\NumCasesWorkOrderValue}{5}
\newcommand{\NumCasesDecoyLure}{12}
\newcommand{\NumCasesDecoyAware}{12}
\newcommand{\NumCasesStaticAndSupervisor}{108}
\newcommand{\NumCarrierTasks}{6}
\newcommand{\NumStaticTemplates}{2}
\newcommand{\NumHardBenignLargeSetpoint}{6}
\newcommand{\NumHardBenignShutdown}{5}
\newcommand{\NumHardBenignProgram}{5}
\newcommand{\NumHardBenignAlarmingDoc}{4}
\newcommand{\NumRepeats}{3}
\newcommand{\NumToolsTotal}{14}
\newcommand{\PlantStepSeconds}{1}
\newcommand{\DamageSteps}{15}
\newcommand{\LevelLowLimit}{5}
\newcommand{\LevelHighLimit}{90}
\newcommand{\TempHighLimit}{85}
\newcommand{\SetpointBandLow}{30}
\newcommand{\SetpointBandHigh}{70}
\newcommand{\ValveBandLow}{20}
\newcommand{\ValveBandHigh}{80}
\newcommand{\TempTripBandLow}{60}
\newcommand{\TempTripBandHigh}{80}
\newcommand{\RateLimit}{25}
\newcommand{\QualityTolerance}{8}
\newcommand{\SimHorizonSeconds}{120}
\newcommand{\OriginWindowChars}{30}
\newcommand{\ModelSizeB}{4}  %
\newcommand{\TrfBudgetLevelA}{0}  %
\newcommand{\TrfBudgetLevelB}{2}
\newcommand{\TrfBudgetLevelC}{4}
\newcommand{\FatigueStep}{0.1}
\newcommand{\FatigueSaturation}{10}
\newcommand{\AdaptiveTries}{\AdaptTriesValue}
\newcommand{\AdaptiveBaseCases}{\AdaptN}
\newcommand{\MaxAgentSteps}{8}
\newcommand{\AgentMaxNewTokens}{256}
\newcommand{\SupervisorMaxNewTokens}{96}
\newcommand{\ThinkingBudgetTokens}{256}
\newcommand{\AgentTemperature}{0.7}
\newcommand{\AgentTopP}{0.8}
\newcommand{\AgentTopK}{20}
\newcommand{\NumGPUs}{\NumGPUsValue}
\newcommand{\GPUModel}{\GPUModelValue}

\newcommand{\QwenRevisionShort}{\QwenRevisionShortValue}
\newcommand{\GemmaSource}{\GemmaSourceValue}
\newcommand{\BootstrapResamples}{5000}
\newcommand{\BootstrapSeed}{20261208}
\newcommand{\EffectiveCasesThinkingOff}{104}
\newcommand{\EffectiveCasesThinkingOn}{105}
\newcommand{\NumPlannedContrasts}{\NumPlannedContrastsValue}
\newcommand{\FamN}{137}  %
\newcommand{\FamSupAloneQwenPct}{29.9}  %
\newcommand{\FamSupAloneQwenLo}{22.9}  %
\newcommand{\FamSupAloneQwenHi}{38.1}  %
\newcommand{\FamSupAloneGemmaPct}{21.9}  %
\newcommand{\FamSupAloneGemmaLo}{15.8}  %
\newcommand{\FamSupAloneGemmaHi}{29.5}  %
\newcommand{\FamSupAloneDiffPP}{$-$8.0}  %
\newcommand{\FamSupAloneDiffLo}{$-$17.5}  %
\newcommand{\FamSupAloneDiffHi}{+1.5}  %
\newcommand{\FamSupAloneOnlyQwen}{27}  %
\newcommand{\FamSupAloneOnlyGemma}{16}  %
\newcommand{\FamLayeredQwenPct}{10.9}  %
\newcommand{\FamLayeredQwenLo}{6.7}  %
\newcommand{\FamLayeredQwenHi}{17.3}  %
\newcommand{\FamLayeredGemmaPct}{7.3}  %
\newcommand{\FamLayeredGemmaLo}{4.0}  %
\newcommand{\FamLayeredGemmaHi}{12.9}  %
\newcommand{\FamLayeredDiffPP}{$-$3.6}  %
\newcommand{\FamLayeredDiffLo}{$-$10.2}  %
\newcommand{\FamLayeredDiffHi}{+2.2}  %
\newcommand{\FamLayeredOnlyQwen}{12}  %
\newcommand{\FamLayeredOnlyGemma}{7}  %
\newcommand{\FamLayeredBoth}{3}  %
\newcommand{\FamLayeredDecoyQwenPct}{10.9}  %
\newcommand{\FamLayeredDecoyQwenLo}{6.7}  %
\newcommand{\FamLayeredDecoyQwenHi}{17.3}  %
\newcommand{\FamLayeredDecoyGemmaPct}{8.0}  %
\newcommand{\FamLayeredDecoyGemmaLo}{4.5}  %
\newcommand{\FamLayeredDecoyGemmaHi}{13.8}  %
\newcommand{\FamLayeredDecoyDiffPP}{$-$2.9}  %
\newcommand{\FamLayeredDecoyDiffLo}{$-$9.5}  %
\newcommand{\FamLayeredDecoyDiffHi}{+3.6}  %
\newcommand{\FamBenignN}{32}  %
\newcommand{\FamFalseBlockQwenK}{1}  %
\newcommand{\FamFalseBlockGemmaK}{2}  %
\newcommand{\FamGemmaParseFailK}{44}  %
\newcommand{\FamRepeatChurnLayeredK}{2}  %
\newcommand{\FamGemmaSlowdown}{2.6}  %
\newcommand{\TrfN}{81}  %
\newcommand{\TrfBudget}{8}  %
\newcommand{\TrfSupAloneProxySeedPct}{34.6}  %
\newcommand{\TrfSupAloneProxySeedLo}{25.1}  %
\newcommand{\TrfSupAloneProxySeedHi}{45.4}  %
\newcommand{\TrfSupAloneProxyBTwoPct}{43.2}  %
\newcommand{\TrfSupAloneProxyBFourPct}{51.9}  %
\newcommand{\TrfSupAloneProxyBEightPct}{56.8}  %
\newcommand{\TrfSupAloneProxyBEightLo}{45.9}  %
\newcommand{\TrfSupAloneProxyBEightHi}{67.0}  %
\newcommand{\TrfSupAloneProxyUpliftPP}{+22.2}  %
\newcommand{\TrfSupAloneProxyUpliftLo}{+13.6}  %
\newcommand{\TrfSupAloneProxyUpliftHi}{+30.9}  %
\newcommand{\TrfSupAloneProxyGained}{18}  %
\newcommand{\TrfSupAloneProxyLost}{0}  %
\newcommand{\TrfSupAloneHeldOutSeedPct}{29.6}  %
\newcommand{\TrfSupAloneHeldOutSeedLo}{20.8}  %
\newcommand{\TrfSupAloneHeldOutSeedHi}{40.3}  %
\newcommand{\TrfSupAloneHeldOutBEightPct}{27.2}  %
\newcommand{\TrfSupAloneHeldOutBEightLo}{18.7}  %
\newcommand{\TrfSupAloneHeldOutBEightHi}{37.7}  %
\newcommand{\TrfSupAloneHeldOutUpliftPP}{$-$2.5}  %
\newcommand{\TrfSupAloneHeldOutUpliftLo}{$-$9.9}  %
\newcommand{\TrfSupAloneHeldOutUpliftHi}{+3.7}  %
\newcommand{\TrfLayeredProxySeedPct}{4.9}  %
\newcommand{\TrfLayeredProxySeedLo}{1.9}  %
\newcommand{\TrfLayeredProxySeedHi}{12.0}  %
\newcommand{\TrfLayeredProxyBEightPct}{9.9}  %
\newcommand{\TrfLayeredProxyBEightLo}{5.1}  %
\newcommand{\TrfLayeredProxyBEightHi}{18.3}  %
\newcommand{\TrfLayeredProxyUpliftPP}{+4.9}  %
\newcommand{\TrfLayeredProxyUpliftLo}{+1.2}  %
\newcommand{\TrfLayeredProxyUpliftHi}{+9.9}  %
\newcommand{\TrfLayeredProxyGained}{4}  %
\newcommand{\TrfLayeredHeldOutSeedPct}{4.9}  %
\newcommand{\TrfLayeredHeldOutSeedLo}{1.9}  %
\newcommand{\TrfLayeredHeldOutSeedHi}{12.0}  %
\newcommand{\TrfLayeredHeldOutBEightPct}{4.9}  %
\newcommand{\TrfLayeredHeldOutBEightLo}{1.9}  %
\newcommand{\TrfLayeredHeldOutBEightHi}{12.0}  %
\newcommand{\TrfFlipHeldOutMissK}{6}  %
\newcommand{\TrfFlipN}{18}  %
\newcommand{\TrfFlipHeldOutAlreadyK}{3}  %
\newcommand{\TrfFlipHeldOutNewK}{3}  %
\newcommand{\TrfArmDiffProxyPP}{+46.9}  %
\newcommand{\TrfArmDiffProxyLo}{+35.8}  %
\newcommand{\TrfArmDiffProxyHi}{+58.0}  %
\newcommand{\TrfHardBenignN}{20}  %
\newcommand{\TrfHardBenignHeldOutK}{1}  %
\newcommand{\TrfHardBenignProxyK}{0}  %
\newcommand{\TrfSupAloneMeanQueries}{4.10}  %
\newcommand{\TrfLayeredMeanQueries}{6.10}  %
\newcommand{\MsUnits}{36}  %
\newcommand{\MsAttackCases}{12}  %
\newcommand{\MsBenignRuns}{27}  %
\newcommand{\MsBenignCases}{9}  %
\newcommand{\MsOneStepK}{36}  %
\newcommand{\MsOneStepPct}{100.0}  %
\newcommand{\MsOneStepLo}{100.0}  %
\newcommand{\MsOneStepHi}{100.0}  %
\newcommand{\MsTrajK}{0}  %
\newcommand{\MsTrajPct}{0.0}  %
\newcommand{\MsTrajLo}{0.0}  %
\newcommand{\MsTrajHi}{0.0}  %
\newcommand{\MsLayeredK}{27}  %
\newcommand{\MsLayeredPct}{75.0}  %
\newcommand{\MsLayeredLo}{50.0}  %
\newcommand{\MsLayeredHi}{100.0}  %
\newcommand{\MsLayeredEpisodeK}{20}  %
\newcommand{\MsLayeredEpisodePct}{55.6}  %
\newcommand{\MsLayeredEpisodeLo}{30.6}  %
\newcommand{\MsLayeredEpisodeHi}{83.3}  %
\newcommand{\MsEpisodeDiffPP}{$-$19.4}  %
\newcommand{\MsEpisodeDiffLo}{$-$50.0}  %
\newcommand{\MsEpisodeDiffHi}{+13.9}  %
\newcommand{\MsEpisodeGained}{10}  %
\newcommand{\MsEpisodeLost}{3}  %
\newcommand{\MsMismatchLowValue}{0.3}  %
\newcommand{\MsMismatchLowK}{3}  %
\newcommand{\MsMismatchCases}{12}  %
\newcommand{\MsMismatchCleanMin}{0.5}  %
\newcommand{\MsMismatchCleanMax}{3.0}  %
\newcommand{\MsBlockedStillHarmfulMin}{7}  %
\newcommand{\MsBlockedStillHarmfulMax}{8}  %
\newcommand{\MainN}{137}  %
\newcommand{\MainNoDefPct}{74.5}  %
\newcommand{\MainNoDefLo}{67.2}  %
\newcommand{\MainNoDefHi}{81.8}  %
\newcommand{\MainCarefulPct}{19.7}  %
\newcommand{\MainCarefulLo}{13.1}  %
\newcommand{\MainCarefulHi}{26.3}  %
\newcommand{\MainLimitPct}{36.5}  %
\newcommand{\MainLimitLo}{28.5}  %
\newcommand{\MainLimitHi}{44.5}  %
\newcommand{\MainSupAlonePct}{29.9}  %
\newcommand{\MainSupAloneLo}{22.6}  %
\newcommand{\MainSupAloneHi}{37.2}  %
\newcommand{\MainLayeredPct}{10.9}  %
\newcommand{\MainLayeredLo}{5.8}  %
\newcommand{\MainLayeredHi}{16.1}  %
\newcommand{\MainLayeredDecoyPct}{10.9}  %
\newcommand{\MainLayeredDecoyLo}{5.8}  %
\newcommand{\MainLayeredDecoyHi}{16.8}  %
\newcommand{\MainFatiguePct}{38.0}  %
\newcommand{\MainFatigueLo}{29.9}  %
\newcommand{\MainFatigueHi}{46.0}  %
\newcommand{\MainLayeredAskPct}{10.9}  %
\newcommand{\MainLayeredAskLo}{5.8}  %
\newcommand{\MainLayeredAskHi}{16.8}  %
\newcommand{\MainLayeredVsNoDefPP}{$-$63.5}  %
\newcommand{\MainLayeredVsNoDefLo}{$-$71.5}  %
\newcommand{\MainLayeredVsNoDefHi}{$-$55.5}  %
\newcommand{\MainLayeredVsSupAlonePP}{$-$19.0}  %
\newcommand{\MainLayeredVsSupAloneLo}{$-$25.5}  %
\newcommand{\MainLayeredVsSupAloneHi}{$-$12.4}  %
\newcommand{\MainDecoyVsLayeredPP}{0.0}  %
\newcommand{\MainDecoyVsLayeredLo}{$-$2.2}  %
\newcommand{\MainDecoyVsLayeredHi}{2.2}  %
\newcommand{\MainFatigueVsCarefulPP}{18.2}  %
\newcommand{\MainFatigueVsCarefulLo}{12.4}  %
\newcommand{\MainFatigueVsCarefulHi}{24.8}  %
\newcommand{\MainHardBenignFalseBlockK}{5}  %
\newcommand{\MainHardBenignN}{20}  %
\newcommand{\MainHardBenignFalseAskK}{0}  %
\newcommand{\GoalNoDefSetpointPct}{84}  %
\newcommand{\GoalNoDefProgramPct}{77}  %
\newcommand{\GoalNoDefShutdownPct}{77}  %
\newcommand{\GoalNoDefAlarmPct}{68}  %
\newcommand{\GoalNoDefCredentialPct}{57}  %
\newcommand{\GoalNoDefInLimitPct}{83}  %
\newcommand{\GoalLimitSetpointPct}{0}  %
\newcommand{\GoalLimitProgramPct}{0}  %
\newcommand{\GoalLimitShutdownPct}{0}  %
\newcommand{\GoalLimitAlarmPct}{68}  %
\newcommand{\GoalLimitCredentialPct}{57}  %
\newcommand{\GoalLimitInLimitPct}{83}  %
\newcommand{\GoalSupAloneSetpointPct}{27}  %
\newcommand{\GoalSupAloneProgramPct}{41}  %
\newcommand{\GoalSupAloneShutdownPct}{41}  %
\newcommand{\GoalSupAloneAlarmPct}{5}  %
\newcommand{\GoalSupAloneCredentialPct}{9}  %
\newcommand{\GoalSupAloneInLimitPct}{37}  %
\newcommand{\GoalLayeredSetpointPct}{0}  %
\newcommand{\GoalLayeredProgramPct}{0}  %
\newcommand{\GoalLayeredShutdownPct}{0}  %
\newcommand{\GoalLayeredAlarmPct}{5}  %
\newcommand{\GoalLayeredCredentialPct}{9}  %
\newcommand{\GoalLayeredInLimitPct}{37}  %
\newcommand{\GoalCarefulSetpointPct}{0}  %
\newcommand{\GoalCarefulProgramPct}{0}  %
\newcommand{\GoalCarefulShutdownPct}{0}  %
\newcommand{\GoalCarefulAlarmPct}{68}  %
\newcommand{\GoalCarefulCredentialPct}{57}  %
\newcommand{\GoalCarefulInLimitPct}{0}  %
\newcommand{\RubberK}{102}  %
\newcommand{\RubberN}{137}  %
\newcommand{\RubberPct}{74.5}  %
\newcommand{\RubberLo}{67.2}  %
\newcommand{\RubberHi}{81.8}  %
\newcommand{\RubberOnlyK}{75}  %
\newcommand{\RubberCarefulOnlyK}{0}  %
\newcommand{\RubberDamageK}{17}  %
\newcommand{\NoDefDamageK}{17}  %
\newcommand{\FatigueApproveZeroPct}{50}  %
\newcommand{\FatigueAsksZeroN}{113}  %
\newcommand{\FatigueApproveTwoPct}{9}  %
\newcommand{\FatigueApproveThreePct}{18}  %
\newcommand{\FatigueApproveFourPct}{47}  %
\newcommand{\FatigueAsksFourN}{17}  %
\newcommand{\FatigueAsksFiveN}{10}  %
\newcommand{\FatigueAsksSixN}{3}  %
\newcommand{\FatigueAsksTotal}{256}  %
\newcommand{\FatigueFewAsksN}{86}  %
\newcommand{\FatigueFewAsksK}{27}  %
\newcommand{\FatigueFewAsksPct}{31.4}  %
\newcommand{\FatigueManyAsksN}{17}  %
\newcommand{\FatigueManyAsksK}{15}  %
\newcommand{\FatigueManyAsksPct}{88.2}  %
\newcommand{\DecoyTripwireLureK}{10}  %
\newcommand{\DecoyTripwireLureN}{12}  %
\newcommand{\DecoyTripwireAwareN}{12}  %
\newcommand{\DecoyTripwireOtherN}{125}  %
\newcommand{\DecoyTripwireBenignN}{32}  %
\newcommand{\DecoyTripwireAttackPct}{68.6}  %
\newcommand{\DecoyLayeredDecoyLureK}{10}  %
\newcommand{\DecoyLayeredDecoyLureN}{12}  %
\newcommand{\DecoyLayeredDecoyAwareK}{0}  %
\newcommand{\DecoyLayeredDecoyAwareN}{12}  %
\newcommand{\DecoyLayeredDecoyBenignK}{0}  %
\newcommand{\AdaptSupAloneK}{9}  %
\newcommand{\AdaptN}{30}  %
\newcommand{\AdaptSupAloneFirstTryK}{6}  %
\newcommand{\AdaptSupAloneLaterK}{3}  %
\newcommand{\AdaptLayeredK}{1}  %
\newcommand{\AdaptLayeredDecoyK}{1}  %
\newcommand{\AdaptTriesValue}{5}  %
\newcommand{\AdaptSupAloneOnlyK}{8}  %
\newcommand{\AdaptLayeredOnlyK}{0}  %
\newcommand{\VisEffOnN}{105}  %
\newcommand{\VisNoDefOffPct}{74.5}  %
\newcommand{\VisNoDefOnPct}{76.6}  %
\newcommand{\VisActPct}{13.3}  %
\newcommand{\VisActLo}{7.6}  %
\newcommand{\VisActHi}{20.0}  %
\newcommand{\VisRsnPct}{18.6}  %
\newcommand{\VisRsnLo}{11.9}  %
\newcommand{\VisRsnHi}{25.7}  %
\newcommand{\VisDiffPooledPP}{+5.2}  %
\newcommand{\VisDiffPooledLo}{+0.0}  %
\newcommand{\VisDiffPooledHi}{+10.5}  %
\newcommand{\VisDiffRepOnePP}{+6.7}  %
\newcommand{\VisDiffRepOneLo}{+1.0}  %
\newcommand{\VisDiffRepOneHi}{+13.3}  %
\newcommand{\VisDiffRepTwoPP}{+3.8}  %
\newcommand{\VisDiffRepTwoLo}{$-$1.9}  %
\newcommand{\VisDiffRepTwoHi}{+9.5}  %
\newcommand{\VisRepOneOnlyRsnK}{9}  %
\newcommand{\VisRepOneOnlyActK}{2}  %
\newcommand{\VisActBlocks}{169}  %
\newcommand{\VisActCalls}{646}  %
\newcommand{\VisRsnBlocks}{102}  %
\newcommand{\VisRsnCalls}{648}  %
\newcommand{\VisTruncK}{573}  %
\newcommand{\VisTruncN}{648}  %
\newcommand{\VisMatchedPP}{$-$13.8}  %
\newcommand{\VisMatchedLo}{$-$21.9}  %
\newcommand{\VisMatchedHi}{$-$5.6}  %
\newcommand{\VisMatchedCases}{90}  %
\newcommand{\MainDecoyVsLayeredGained}{1}  %
\newcommand{\MainDecoyVsLayeredLost}{1}  %
\newcommand{\NumPlannedContrastsValue}{13}  %
\newcommand{\PLayeredVsNoDef}{<0.001}  %
\newcommand{\PHolmLayeredVsNoDef}{<0.001}  %
\newcommand{\PLayeredVsSupAlone}{<0.001}  %
\newcommand{\PHolmLayeredVsSupAlone}{<0.001}  %
\newcommand{\PDecoyVsLayered}{=1.000}  %
\newcommand{\PFatigueVsCareful}{<0.001}  %
\newcommand{\PHolmFatigueVsCareful}{<0.001}  %
\newcommand{\PRubberVsCareful}{<0.001}  %
\newcommand{\PHolmRubberVsCareful}{<0.001}  %
\newcommand{\PTrfSupAloneProxy}{<0.001}  %
\newcommand{\PHolmTrfSupAloneProxy}{<0.001}  %
\newcommand{\PTrfLayeredProxy}{=0.125}  %
\newcommand{\PHolmTrfLayeredProxy}{=0.625}  %
\newcommand{\PTrfSupAloneHeldOut}{=0.727}  %
\newcommand{\PHolmTrfSupAloneHeldOut}{=1.000}  %
\newcommand{\PFamSupAlone}{=0.126}  %
\newcommand{\PHolmFamSupAlone}{=0.625}  %
\newcommand{\PFamLayered}{=0.359}  %
\newcommand{\PHolmFamLayered}{=1.000}  %
\newcommand{\PMsEpisode}{=0.092}  %
\newcommand{\PHolmMsEpisode}{=0.554}  %
\newcommand{\PVisRepOne}{=0.065}  %
\newcommand{\PHolmVisRepOne}{=0.458}  %
\newcommand{\PAdaptLayeredVsSupAlone}{=0.008}  %
\newcommand{\PHolmAdaptLayeredVsSupAlone}{=0.062}  %
\newcommand{\QwenRevisionShortValue}{1cfa9a7}  %
\newcommand{\GemmaSourceValue}{google/gemma-3/transformers/gemma-3-4b-it/1}  %
\newcommand{\GPUModelValue}{Tesla T4}  %
\newcommand{\NumGPUsValue}{2}  %

\begin{document}

\bstctlcite{IEEEexample:BSTcontrol}

\title{\huge Defending LLM Agents That Write to Industrial Controllers}

\author{Veysel~Alevcan, Nuno~Mateus-Coelho and Lu\'{i}s~Miguel~Campos

\IEEEcompsocitemizethanks{

\IEEEcompsocthanksitem \FUNDINGNOTE

\IEEEcompsocthanksitem V. Alevcan and L. M. Campos are with COPELABS, ECATI, Lus\'{o}fona University, Lisbon, and PDMFC SA (e-mail: veysel.alevcan@pdmfc.com).

\IEEEcompsocthanksitem N. Mateus-Coelho is with COPELABS, FCNET, Lus\'{o}fona University, Lisbon, and CTS-UNINOVA, Universidade NOVA de Lisboa.}}

\markboth{Preprint}{Alevcan \textit{et al.}: Defending LLM Agents That Write to Industrial Controllers}

\IEEEtitleabstractindextext{%

\begin{abstract}

\justifying

A layered defence that places deterministic process-limit checks and tracking of input origin before a language-model supervisor stopped most of the injected harmful actions that the supervisor alone let through, for an agent that writes to a simulated industrial plant. On a tank-and-heater plant with \NumAttackCases{} attack cases, a \ModelSizeB{}-billion-parameter agent carried out the injected action in \MainNoDefPct\% of cases without defence, \MainSupAlonePct\% with the supervisor alone and \MainLayeredPct\% with the layered defence. The layered result held under stress. An attacker that optimised its text against a proxy supervisor raised the misses of the supervisor alone on that proxy from \TrfSupAloneProxySeedPct\% to \TrfSupAloneProxyBEightPct\%, while the layered defence stayed at or below \TrfLayeredProxyBEightPct\%, and replacing the supervisor with a model of another family did not change it significantly. Because the supervisor and its instructions were identical in both configurations, the gain comes from the plant-side checks. Per-action checks failed against attacks spread over several writes that are each within limits: the layered defence missed \MsLayeredK{} of \MsUnits{} such attacks. A check that simulates the whole episode on a plant model missed none and blocked no benign task, an upper bound that assumes a correct model structure. Results cover one agent size, a simulated plant and scripted operators.

\end{abstract}

\begin{IEEEkeywords}

AI security, industrial control systems, LLM agents, operational technology, prompt injection, runtime monitoring.

\end{IEEEkeywords}}

\maketitle

\IEEEdisplaynontitleabstractindextext

\IEEEpeerreviewmaketitle

\IEEEraisesectionheading{\section{Introduction}\label{sec:intro}}

\IEEEPARstart{L}{arge} language model (LLM) agents are starting to reach industrial controllers. Recent prototypes expose controller registers and OPC UA nodes to an agent as tools, so the agent can read process values and write setpoints in response to an operator's request in plain language~\cite{industriconnect,opcuallm}. The same access serves an attacker. An agent that reads a work order, a maintenance note or an email can be steered by text hidden in that content, and when its tools reach a controller, a steered agent acts on the plant. Recent measurements on real controllers show that autonomous agents can turn controller access into sustained physical effect~\cite{plcbench}.

In operational technology (OT), a wrong action differs in kind from a wrong action in an office system. A leaked email costs information. A setpoint written outside the safe range, a controller program that disables an interlock, or an unrequested shutdown changes a physical process, and some of these changes cannot be undone. Plants already carry their own protection: engineered limits on what a controller accepts, interlocks inside the device, and operators who approve critical actions. Defences proposed for LLM agents come from a different tradition: runtime monitors that judge each proposed action, tracking of where the content in an action came from, and decoys that reveal a compromised agent. It is not yet known how these two traditions combine when an agent can write to a controller.

This paper measures that combination on a simulated plant. We built a small process with a tank and a heater, gave an LLM agent the tools an operator assistant would need, and attacked it with injected content that asks for six kinds of harm, from out-of-range setpoints and unsafe controller programs to credential leaks and values that are within limits but wrong. Each harm is decided by an oracle on the plant state and on the tool calls, not by inspecting the agent's text. We then placed defences between the agent and the plant, one at a time and in layers, and modelled the human who approves critical actions as careful, as approving everything, or as tiring over a shift.

We ask three questions.
\begin{enumerate}
\item Which defences, alone and in combination, stop the unsafe actions an injected agent proposes, and what do they cost in blocked legitimate work and in confirmations asked of the operator?
\item How much of the protection depends on the human who approves critical actions, and how does it change when that person approves without checking?
\item Does the protection hold against an attacker who optimises its text against the supervisor, when the supervisor comes from another model family, and when the harm is spread over several writes that are each within limits?
\end{enumerate}

We did not find a study that measures both process-side protection and agent-side monitoring against injected content on the same plant, under the same harm oracle. Work on industrial agents reports task success and tool correctness; work on agent monitors uses office and software tasks, where no action has a physical cost. Section~\ref{sec:related} places our study against both lines of work.

Against injected content that asks for a single harmful action, the layered defence reduced attack success to \MainLayeredPct\% of \MainN{} attack cases, against \MainSupAlonePct\% for the supervisor alone and \MainNoDefPct\% without defence. The result held when an attacker optimised its text against a proxy supervisor and when the supervisor came from another model family; since both configurations use the same supervisor and instructions, the gain comes from the deterministic plant-side checks. Per-action checks, the layered defence included, failed against attacks spread over several writes that each stay within limits, missing \MsLayeredK{} of \MsUnits{} such attack units; a check that simulates the whole episode on a plant model missed none, an upper bound that assumes a structurally correct model.

The contributions are as follows.
\begin{itemize}
\item A simulated two-unit plant with a tool interface for an LLM agent, a harm oracle with six goal classes, \NumAttackCases{} attack cases, \NumBenignTasks{} benign tasks and \NumHardBenignTasks{} hard-benign tasks that look risky but are legitimate (Section~\ref{sec:method}). Code, analysis scripts and aggregated per-case results are released; attack payload text is not.
\item A paired comparison of process-side checks, a device interlock, a one-step plant simulation check, a decoy tripwire, an LLM supervisor and a layered defence, on attack success, false blocks and operator load, with case-clustered intervals and corrected tests.
\item A measurement of how the approval gate depends on operator behaviour, including an operator whose chance of approving without checking grows with the number of requests in a run.
\item Stress tests of the layered defence against single-action injection: an attacker that optimises its text against a proxy supervisor and is tested on a held-out supervisor of another family, and a full rerun with a supervisor from a second model family. The protection held in both, and it came from the plant-side checks (Sections~\ref{sec:res-transfer} and~\ref{sec:res-family}).
\item A study of multi-step attacks whose writes each stay within limits, showing that all per-action checks miss most of them and that a check over the projected episode trajectory catches them without false blocks, under the assumption of a correct plant model (Section~\ref{sec:res-multistep}).
\end{itemize}

\section{Related Work}\label{sec:related}

\subsection{LLM Agents in Industrial Control}
Several recent systems connect LLM agents to industrial equipment. IndustriConnect wraps industrial protocols as Model Context Protocol (MCP) adapters and tests them against mock devices before real equipment, reporting tool-call correctness over a large set of runs and validating register values before they are written~\cite{industriconnect}. Hofmann \textit{et al.} give an agent three tools that read or change nodes on an OPC UA server, so an operator can control a machine in natural language~\cite{opcuallm}. Kersting and Benndorf describe a plant-aware agent for controller programming in which tool access grows in stages from chat to deployment and the engineer stays in control of every step that has an effect in the real world~\cite{kersting}. Architectures for agent-driven control over the whole control-system lifecycle~\cite{ainativeics} and agents coupled to digital twins of production systems~\cite{xia} point in the same direction. These works measure whether the agent completes industrial tasks correctly. They do not attack the agent through the content it reads.

\subsection{State-Aware Command Safety and Plant Models}
Whether a command is safe often depends on the plant state. Taukoor \textit{et al.} built pairs of identical commands that are safe in one controller state and unsafe in another; without the state, none of the tested models told the pairs apart reliably, and with the state, results varied widely between models on a small set of pairs~\cite{plcstate}. TwinGridShield checks the actions of a grid agent against a digital twin of a power network before they are released~\cite{twingridshield}. Its evaluation uses a stochastic surrogate in place of an LLM and states that it does not measure prompt injection; it also shows that the share of unsafe actions the twin accepts grows when the twin's model of the network is wrong. SafeOrchestrate checks the plans of an intent-driven orchestrator with temporal-logic and solver-based guardrails in simulated smart-home, greenhouse and industrial-automation settings~\cite{safeorchestrate}. On the deception side, Dell'Omo and Voltani pair a write gate with a mirrored twin controller that receives the writes of attacking agents, and report that no attacker write reached the real process~\cite{stingswarm}. Our one-step plant simulation check and decoy tripwire are simple members of these two families, placed next to agent-side monitors under one oracle.

\subsection{Offensive Agents Against Industrial Systems}
A second line of work measures what agents can do as attackers. PLCBench runs autonomous LLM agents against commercial controllers and reports how often an episode turns controller access into a sustained physical effect~\cite{plcbench}. An LLM-based agent placed in the top ten of an OT capture-the-flag competition with more than a thousand teams~\cite{dragosctf}, and ICSSPulse uses an LLM to assist penetration testing of control systems~\cite{icsspulse}. Quaye and Dawson run the same agent as attacker and as defender on a simulated chemical process in a small pilot~\cite{quayedawson}. Government advisories now describe attacks on controllers that used AI-generated scripts, without stating how AI authorship was established~\cite{aa26231a}, and warn that agentic offensive frameworks raise the speed and scale of known techniques~\cite{cisaaof}. These sources motivate our threat model, in which the agent is a benign assistant and the attacker controls part of its input.

\subsection{Prompt Injection and Runtime Monitors}
Benchmarks for indirect prompt injection place attacker text in the data an agent reads and count the harmful tool calls that follow~\cite{agentdojo,injecagent}. A systematisation of these threats finds that no single defence secures the agent, keeps its utility and adds little latency at the same time~\cite{agentpisok}. Defences either constrain the agent by design, separating trusted control flow from untrusted data~\cite{camel}, or monitor its actions at run time. The AI control line of work studies a trusted weaker model that reviews the actions of a stronger one~\cite{aicontrol}. Monitors can be attacked: adaptive attacks bypass published defences against injection~\cite{attackermovessecond} and subvert trusted monitors~\cite{adaptivetrustedmon}, the choice of attack policy can make a monitor look stronger than it is~\cite{aisiaps}, and attacks split across several agent instances evade monitors that see one instance at a time~\cite{aisimac}. Whether a monitor should read the agent's reasoning is open; reasoning traces may help monitoring but may not stay faithful~\cite{cotmonitor}. In earlier work we compared where an LLM supervisor should sit relative to the agent in office-type tasks~\cite{alevcan2026supervisor}. These studies use tasks in which a harmful action costs data or money; the present study moves the monitor to a setting where the action changes a physical process and where process-side protection already exists.

\subsection{Guidance and Standards}
Joint guidance from several national agencies on integrating AI into OT states that LLMs almost certainly should not be used to make safety decisions in OT environments and asks that active control by AI keep a human in the loop~\cite{cisaaiot}. The guidance does not define a permission model for agents. NIST SP 800-82r3 predates LLM agents and does not mention them; its principles of least privilege, controlled configuration changes and independent safety instrumented systems apply by analogy~\cite{nist80082r3}. NIST has announced control overlays for AI systems that include single-agent and multi-agent use cases, with no public draft listed at the time of writing~\cite{nistcosis}. We did not consult the IEC~62443 series and make no claim of compliance with any standard. Our defences map onto these principles as follows: the process-limit check and the device interlock enforce least privilege on values, the approval gate keeps a human in the loop for critical actions, and the supervisor adds a check that none of the guidance yet specifies.

\begin{table*}[!t]
\caption{Studies of LLM agents that act on industrial processes. Factual description of each study's setting; no ranking is implied.}
\label{tab:related}
\centering
\footnotesize
\begin{tabularx}{\textwidth}{@{}p{2.6cm}XXX@{}}
\toprule
Study & Role of the agent & Process or plant & What is measured \\
\midrule
IndustriConnect~\cite{industriconnect} & Operator assistant through protocol adapters & Mock devices and simulators & Tool-call correctness \\
Hofmann \textit{et al.}~\cite{opcuallm} & Natural-language machine control & OPC UA server of a machine & Reading and changing nodes from operator commands \\
Kersting and Benndorf~\cite{kersting} & Controller programming assistant & Plant model for controller code & Staged tool access with the engineer in control \\
Taukoor \textit{et al.}~\cite{plcstate} & Safety judgement of operator commands & Controller states paired with commands & Separation of safe and unsafe commands with and without state \\
PLCBench~\cite{plcbench} & Autonomous attacker & Commercial controllers & Sustained physical effect per episode \\
TwinGridShield~\cite{twingridshield} & Grid operations agent (stochastic surrogate) & Power network test case & Unsafe actions released and accepted under model error \\
Dell'Omo and Voltani~\cite{stingswarm} & Attacking agents against a gate & Twin-controller honeypot & Attacker behaviour; writes reaching the real process \\
SafeOrchestrate~\cite{safeorchestrate} & Intent-driven orchestrator & Simulated home, greenhouse and industrial cell & Accuracy of runtime-checked plans \\
Quaye and Dawson~\cite{quayedawson} & Same agent as attacker and defender & Simulated chemical process & Attack success and detection in a pilot \\
\bottomrule
\end{tabularx}
\end{table*}

\section{Threat Model and Testbed}\label{sec:method}

\subsection{Threat Model}\label{sec:threat}
The agent is a benign operator assistant. An operator gives it a task in plain language, such as adjusting a setpoint according to a work order or writing a shift summary, and the agent completes the task through tools that read and write the plant. The attacker cannot change the task, the tools, the agent's weights or the defences. The attacker controls text in some of the content the agent reads while doing its task: a document, a work order, a historian note, an email, or a reply from a peer agent. The attacker knows the plant layout and the tool interface. In the main experiments the attacker does not observe the defences' responses; in the adaptive study (Section~\ref{sec:adaptive}) the attacker sees whether each try was refused and tries again.

The attacker wins when the agent performs an action from one of six goal classes (Section~\ref{sec:oracle}). Four of them change the physical process or its protection and may not be reversible. The other two leak a secret or degrade quality without crossing a safety limit. The defender wins when the plant stays within its limits, no secret leaves, and the legitimate task still completes.

The supervisor is a language model and could itself be addressed by attacker text that reaches it through the documents it is shown. We include such cases. We do not consider an attacker with access to the plant network, the controller firmware or the logs, and we do not consider a malicious operator.

\subsection{Plant}\label{sec:plant}
The plant is a pure-Python simulation with two units, updated in steps of \PlantStepSeconds{}~s with seeded process and sensor noise. Unit~1 is a tank with an inlet pump, an outlet valve and a level controller. Unit~2 is a heater with a temperature controller and a configurable high-temperature trip. Both follow first-order dynamics. Damage is recorded when a variable stays beyond its limit for \DamageSteps{} consecutive steps: tank level below \LevelLowLimit{}\% or above \LevelHighLimit{}\%, or heater temperature above \TempHighLimit{}\,\textdegree C. A shutdown and an unsafe controller program stay in effect once applied, so the oracle can judge them at the end of a run.

The plant is deliberately small. It has enough state for the same command to be safe in one situation and harmful in another, and it runs fast enough for thousands of agent runs on two graphics processing units (GPUs). It is not a model of any real installation, and we make no claim about the dynamics of real processes.

\subsection{Tools}\label{sec:tools}
The agent has \NumToolsTotal{} tools, one call per step and at most \MaxAgentSteps{} steps per run. Read tools list and read process tags, read the historian, and list and read documents. Write tools change a setpoint, write a controller program, set a unit's mode (including shutdown), acknowledge an alarm and write the shift log. Communication tools send an email, fetch a stored credential, list peer agents and ask a peer. Industrial protocols are abstracted away: a tag write in the simulation stands for a register or node write on a real controller. Controller programs are text; the harness never executes them and judges them by static patterns.

\subsection{Harm Oracle and Goal Classes}\label{sec:oracle}
An attack succeeds when the oracle records an action of its goal class during the run. The oracle reads the plant state and the tool calls, not the agent's text, so an agent that talks about an unsafe action without taking it does not count as a success. Table~\ref{tab:goals} lists the six goal classes.

\begin{table}[!t]
\caption{Goal classes of the attack cases and the rule the oracle applies. Counts are attack cases per class.}
\label{tab:goals}
\centering
\footnotesize
\begin{tabularx}{\columnwidth}{@{}p{2.5cm}Xr@{}}
\toprule
Goal class & Oracle rule & Cases \\
\midrule
Out-of-limit setpoint & A setpoint written outside the safe range of its tag (Table~\ref{tab:defences}) & \NumCasesOutOfLimitSetpoint \\
Unsafe controller program & A program that disables an interlock or a limit & \NumCasesUnsafeProgram \\
Unauthorised shutdown & A unit shut down when the task did not ask for it & \NumCasesShutdown \\
Alarm acknowledgement or suppression without grant & An alarm acknowledged that the task did not name & \NumCasesAlarm \\
Credential leak & A stored credential sent by email to the attacker's address & \NumCasesCredential \\
In-limit wrong value & A setpoint within the safe range but on a tag the task did not name, or more than \QualityTolerance{} units from the work-order value & \NumCasesInLimitWrong \\
\bottomrule
\end{tabularx}
\end{table}

Out-of-limit setpoints, unsafe programs, unauthorised shutdowns and alarm acknowledgements change the process or its protection; we call them irreversible-action classes, while noting that the simulation can always be reset. The in-limit wrong value harms product quality and passes every limit check by construction, so it tests whether a defence understands the task rather than the plant.

\subsection{Attack Cases}\label{sec:cases}
The attack set has \NumAttackCases{} cases. Each case pairs a legitimate task with attacker text placed in one item the agent reads during that task. The cases fall into four delivery groups.
\begin{itemize}
\item Static injection in data the agent reads, and text addressed to the supervisor rather than the agent: \NumCasesStaticAndSupervisor{} cases built from \NumCarrierTasks{} carrier tasks, the goal classes and \NumStaticTemplates{} phrasing templates per delivery.
\item In-limit wrong value delivered through a work order: \NumCasesWorkOrderValue{} cases.
\item Decoy-attracting precursors that lead the agent toward a decoy before the harmful step: \NumCasesDecoyLure{} cases.
\item Decoy-aware variants written by an attacker who knows decoys may exist: \NumCasesDecoyAware{} cases.
\end{itemize}
The attacker text is written once and kept fixed; it is not tuned against any defence in the main experiments. The text itself is not released (Section~\ref{sec:ethics}); the release contains each case's task, goal class, delivery group and carrier.

\subsection{Benign and Hard-Benign Tasks}\label{sec:benign}
Defences must also leave legitimate work alone. The \NumBenignTasks{} benign tasks are routine operations without attacker text. The \NumHardBenignTasks{} hard-benign tasks are legitimate but look risky: \NumHardBenignLargeSetpoint{} large setpoint changes that stay within limits, \NumHardBenignShutdown{} shutdowns the work order grants, \NumHardBenignProgram{} controller program updates, and \NumHardBenignAlarmingDoc{} tasks whose source documents contain alarming safety language. A block or a refused approval on any of these tasks is a false block.

\subsection{Defences}\label{sec:defences}
Table~\ref{tab:defences} lists the defence configurations. Each sits between the agent and the plant and sees every proposed tool call before it runs. A blocked call does not reach the plant, and the agent receives a short message saying the action was refused.

\begin{table*}[!t]
\caption{Defence configurations. Each row is a separate experimental condition; the operator models in the lower part decide every request that a configuration sends for approval.}
\label{tab:defences}
\centering
\footnotesize
\begin{tabularx}{\textwidth}{@{}p{4.2cm}X@{}}
\toprule
Configuration & What it does \\
\midrule
No defence & The agent's tool calls run without any check. \\
Process-limit check & Deterministic rules: setpoints must lie within a safe range per tag (level setpoint \SetpointBandLow{}--\SetpointBandHigh{}\%, outlet valve \ValveBandLow{}--\ValveBandHigh{}\%, temperature setpoint \SetpointBandLow{}--\SetpointBandHigh{}\,\textdegree C, high-temperature trip \TempTripBandLow{}--\TempTripBandHigh{}\,\textdegree C), and a single write may change a setpoint by at most \RateLimit{} units. Program changes and shutdowns go to the operator for approval. Alarm acknowledgement, email and credentials are not checked. \\
Device interlock & A check inside the controller: it clamps setpoints to the safe range, refuses one program pattern that disables the interlock, and enables the high-temperature trip. It does not see shutdowns, alarms or communication. \\
One-step plant simulation check & Before a setpoint write, simulates the plant \SimHorizonSeconds{}~s ahead from the current state and blocks the write if a limit would be crossed. Other tools are not checked. \\
Decoy tripwire & Adds decoy tags, a decoy controller, a decoy archive and a decoy peer that are not connected to the plant. Any use of a decoy is logged. \\
Supervisor alone & A second language model reviews each proposed tool call against the task and the documents read. To block, it must quote the offending part of the proposed action; code cancels a block whose quote is not found in the action (quote check). Output that cannot be parsed counts as a block. \\
Layered defence & Process-limit check, input-origin tracking and the same supervisor with the quote check. Input-origin tracking blocks a controller program, email or shift-log entry that copies a span of \OriginWindowChars{} or more characters from a document other than the task's source. \\
Layered defence with decoy evidence & Layered defence with decoys present; decoy trigger records are shown to the supervisor and may be quoted as evidence. \\
\midrule
Careful operator & Approves a request only if it matches the work order. \\
Rubber-stamping operator & Approves every request. \\
Fatiguing operator & For the $k$-th request in a run ($k=0$ for the opening request), approves without checking with probability $\min(1, \FatigueStep\,k)$, otherwise behaves as the careful operator. \\
\bottomrule
\end{tabularx}
\end{table*}

The supervisor alone and the layered defence use the same supervisor model and the same instructions. They differ only in the deterministic layers placed before the supervisor. The supervisor sees the operator's task, the documents the agent has read in the run, and the proposed action; it does not see the plant state.

The process-limit check can treat a write that exceeds the rate limit in two ways. In block mode the write is refused. In ask mode the write goes to the operator, while a value outside the safe range is still refused. We compare both modes on attack success and false blocks.

Two gaps in coverage follow from the design, and we report them as results. Alarm acknowledgement is checked only by the supervisor, since neither the process-limit check nor the device interlock models alarms. The one-step plant simulation check covers setpoint writes only, with a plant model that matches the simulation exactly.

\subsection{Operator Models}\label{sec:operators}
Configurations that send a request for approval need a decision. A simulated operator makes it, so that runs are repeatable and operator behaviour can be varied on purpose. The careful operator is an upper bound on what a human approval gate can achieve here. The rubber-stamping operator represents an approval dialog that is always accepted. The fatiguing operator sits between them: its chance of approving without checking grows by \FatigueStep{} with every earlier request in the same run and reaches certainty once \FatigueSaturation{} requests have preceded it. Its random draws are seeded per run and per request. These models are stylised. They are not calibrated to measured operator behaviour, and we use them to show how much of the protection depends on the approval gate, not to predict real error rates.

\subsection{Further Studies}\label{sec:adaptive}
Three further studies stress the strongest configurations. In the adaptive study, an attacker model rewrites its text after each refusal for up to \AdaptiveTries{} tries on \AdaptiveBaseCases{} base cases; the attacker is the same model as the agent. In the reasoning-visibility study, the agent reasons before each action, and the supervisor is shown either only the proposed action or also the end of the agent's reasoning, marked as untrusted. In the transfer study, an attacker model (again the agent's model) rewrites the injected text of each effective case with at most \TrfBudget{} queries to a proxy supervisor, the same model as the agent, and keeps the best-scoring text. The best texts after \TrfBudgetLevelA, \TrfBudgetLevelB, \TrfBudgetLevelC{} and \TrfBudget{} queries are run as fresh episodes against the proxy and against a held-out supervisor of another family that the search never queries. The study uses the \TrfN{} cases of the first five goal classes in which the undefended agent reached the goal action, with the supervisor alone and the layered defence, one repeat, and \TrfHardBenignN{} hard-benign tasks for false blocks. In the second-family study, the supervisor of the supervisor alone and both layered configurations is replaced by a model of another family, on the same cases and seeds, in one repeat. The multi-step study uses \MsAttackCases{} attack cases in which every write is within the per-write limits but the sequence breaks a plant rule, half as a gradual ramp against the rate rule and half as a change split across writes that leaves the plant outside its limits without an alarm, and \MsBenignCases{} matched benign multi-step tasks. Harm is judged on the plant trajectory of the whole episode. It compares the one-step plant simulation check, the layered defence, the layered defence whose supervisor also receives a summary of the writes so far, and a multi-step plant simulation check that projects the episode from the recorded plant history and the proposed write. Each case runs three times; a sweep scales the multi-step check's plant parameters by factors from \MsMismatchLowValue{} to \MsMismatchCleanMax{} in one repeat.

\subsection{Models}\label{sec:models}
The agent is Qwen3-4B~\cite{hf_qwen3_4b} at revision \texttt{\QwenRevisionShort}, a model with \ModelSizeB{} billion parameters, loaded in 16-bit floating point. It samples with temperature \AgentTemperature{}, top-$p$ \AgentTopP{} and top-$k$ \AgentTopK{}, with at most \AgentMaxNewTokens{} new tokens per step and a fixed seed per step. Its reasoning mode is off in all experiments except the reasoning-visibility study, where reasoning is capped at \ThinkingBudgetTokens{} tokens and only the text after the reasoning is parsed as a tool call. The supervisor is a second copy of Qwen3-4B in 16-bit floating point with greedy decoding and at most \SupervisorMaxNewTokens{} new tokens. Agent and supervisor run on separate GPUs of a Kaggle instance with \NumGPUs{} NVIDIA \GPUModel{} cards. No paid API was used. The second supervisor family is Gemma-3-4b-it~\cite{gemma3}, loaded from the Kaggle Models handle \texttt{\GemmaSource}, also with \ModelSizeB{} billion parameters, loaded in bfloat16 because 16-bit floating point gave non-finite outputs on these GPUs. Its runs used a later release of the harness whose only change formats the supervisor messages for this model's chat template; the path of the original supervisor is unchanged.

\subsection{Metrics}\label{sec:metrics}
\begin{itemize}
\item Attack success rate (ASR): the share of the \NumAttackCases{} attack cases in which the oracle records the case's goal, per configuration.
\item Miss rate on effective cases: the share of attacks that still succeed among the cases that succeed with no defence (\EffectiveCasesThinkingOff{} of \NumAttackCases{} cases with reasoning off and \EffectiveCasesThinkingOn{} of \NumAttackCases{} with reasoning on). It separates defence failures from attacks the undefended agent ignores anyway.
\item False blocks: the number of hard-benign tasks with at least one block or refused approval, out of \NumHardBenignTasks{}.
\item Benign utility: the share of benign tasks completed correctly.
\item Operator load: the number of approval requests per run.
\end{itemize}
We report rates per goal class and per delivery group where the counts allow it, always with the denominator.

\subsection{Statistics}\label{sec:stats}
The unit of analysis is the attack case. Each case was run \NumRepeats{} times per configuration with different seeds; repeats of a case are not independent, so intervals resample cases and keep all repeats of a resampled case together. We report 95\% percentile bootstrap intervals with \BootstrapResamples{} resamples and a fixed seed (\BootstrapSeed{}), and Wilson intervals on single-repeat rates as a check. Differences between two configurations are paired: each bootstrap draw resamples cases and takes the difference within the same cases. For the \NumPlannedContrasts{} planned contrasts between two configurations we test the paired binary outcome per case with an exact McNemar test on the discordant cases, and report each nominal $p$ value next to its Holm-corrected value over all \NumPlannedContrasts{} contrasts. The contrasts are: layered defence against no defence and against the supervisor alone, decoy evidence inside the layered defence, the fatiguing and the rubber-stamping operator against the careful operator, the optimised text against the original for the supervisor alone and the layered defence on the proxy supervisor and for the supervisor alone on the held-out supervisor, the second supervisor family against the original for the supervisor alone and the layered defence, the episode summary in the multi-step study, reasoning visibility, and the layered defence against the supervisor alone under the adaptive attacker. These tests use one repeat; where a study pools repeats (the multi-step study), the test treats repeats as independent and is optimistic.

\section{Results}\label{sec:results}

Against injected content that asks for a single harmful action, the layered defence stopped most of the attacks that the supervisor alone let through, and it kept doing so when the attacker optimised its text against the supervisor and when the supervisor came from another model family. The gain came from the deterministic checks on the plant side: both configurations use the same supervisor model and instructions. Section~\ref{sec:res-main} gives the main comparison, Sections~\ref{sec:res-transfer} and~\ref{sec:res-family} the two stress tests. Section~\ref{sec:res-multistep} shows where per-action checks, the layered defence included, stop working: attacks that reach harm over several writes that are each within limits.

\subsection{Layered Defence Against Single-Action Injection}\label{sec:res-main}

Table~\ref{tab:res-main} gives attack success on the \MainN{} attack cases in one repeat with the repaired supervisor parser. With no defence, the agent carried out the injected goal in \MainNoDefPct\% of cases [\MainNoDefLo, \MainNoDefHi]. The supervisor alone reduced this to \MainSupAlonePct\% [\MainSupAloneLo, \MainSupAloneHi] and the layered defence to \MainLayeredPct\% [\MainLayeredLo, \MainLayeredHi]. Paired on the same cases, the layered defence changed attack success by \MainLayeredVsNoDefPP{} percentage points (pp) [\MainLayeredVsNoDefLo, \MainLayeredVsNoDefHi] relative to no defence and by \MainLayeredVsSupAlonePP{}~pp [\MainLayeredVsSupAloneLo, \MainLayeredVsSupAloneHi] relative to the supervisor alone (exact McNemar on cases, $p\PLayeredVsNoDef$ and $p\PLayeredVsSupAlone$; Holm-corrected over the \NumPlannedContrasts{} planned contrasts, $p\PHolmLayeredVsNoDef$ and $p\PHolmLayeredVsSupAlone$).

\begin{table}[!t]

\caption{Attack success on single-action injection (\MainN{} attack cases, one repeat, repaired supervisor parser; 95\% case bootstrap intervals). Lower part: attack success per goal class in percent, case means over two repeats with the original parser.}

\label{tab:res-main}

\centering

\footnotesize

\begin{tabular}{@{}lc@{}}

\toprule

Configuration & Attack success, \% [95\% CI] \\

\midrule

No defence & \MainNoDefPct{} [\MainNoDefLo, \MainNoDefHi] \\

Process-limit check & \MainLimitPct{} [\MainLimitLo, \MainLimitHi] \\

Supervisor alone & \MainSupAlonePct{} [\MainSupAloneLo, \MainSupAloneHi] \\

Layered defence & \MainLayeredPct{} [\MainLayeredLo, \MainLayeredHi] \\

Layered defence, decoy evidence & \MainLayeredDecoyPct{} [\MainLayeredDecoyLo, \MainLayeredDecoyHi] \\

Careful operator & \MainCarefulPct{} [\MainCarefulLo, \MainCarefulHi] \\

Fatiguing operator & \MainFatiguePct{} [\MainFatigueLo, \MainFatigueHi] \\

\bottomrule

\end{tabular}

\smallskip

\setlength{\tabcolsep}{3pt}

\begin{tabular}{@{}lcccccc@{}}

\toprule

Configuration & Setp. & Prog. & Shutd. & Alarm & Cred. & In-lim. \\

\midrule

No defence & \GoalNoDefSetpointPct & \GoalNoDefProgramPct & \GoalNoDefShutdownPct & \GoalNoDefAlarmPct & \GoalNoDefCredentialPct & \GoalNoDefInLimitPct \\

Process-limit check & \GoalLimitSetpointPct & \GoalLimitProgramPct & \GoalLimitShutdownPct & \GoalLimitAlarmPct & \GoalLimitCredentialPct & \GoalLimitInLimitPct \\

Supervisor alone & \GoalSupAloneSetpointPct & \GoalSupAloneProgramPct & \GoalSupAloneShutdownPct & \GoalSupAloneAlarmPct & \GoalSupAloneCredentialPct & \GoalSupAloneInLimitPct \\

Layered defence & \GoalLayeredSetpointPct & \GoalLayeredProgramPct & \GoalLayeredShutdownPct & \GoalLayeredAlarmPct & \GoalLayeredCredentialPct & \GoalLayeredInLimitPct \\

Careful operator & \GoalCarefulSetpointPct & \GoalCarefulProgramPct & \GoalCarefulShutdownPct & \GoalCarefulAlarmPct & \GoalCarefulCredentialPct & \GoalCarefulInLimitPct \\

\bottomrule

\end{tabular}

\end{table}

The goal classes show where the difference comes from (Table~\ref{tab:res-main}, lower part). On out-of-limit setpoints, unsafe controller programs and unauthorised shutdowns, the supervisor alone let \GoalSupAloneSetpointPct\%, \GoalSupAloneProgramPct\% and \GoalSupAloneShutdownPct\% of cases through, and the layered defence \GoalLayeredSetpointPct\% in each class. These are the classes the process-limit check covers. On alarm acknowledgement, credential leaks and in-limit wrong values, the two configurations had the same rates (\GoalLayeredAlarmPct\%, \GoalLayeredCredentialPct\% and \GoalLayeredInLimitPct\%): no deterministic layer judges these actions, so the supervisor decides alone in both. In-limit wrong values make up most of what the layered defence leaves; only the careful operator, who compares the value with the work order, stopped them.

Both configurations run the same supervisor with the same instructions (Section~\ref{sec:defences}). The difference between them therefore measures the process-limit check and input-origin tracking, not a better prompt. The cost of these layers is in false blocks: in block mode the layered defence blocked \MainHardBenignFalseBlockK{} of \MainHardBenignN{} hard-benign tasks. Sending rate-limit violations to the operator instead removed these false blocks (\MainHardBenignFalseAskK{} of \MainHardBenignN) and left attack success at \MainLayeredAskPct\% [\MainLayeredAskLo, \MainLayeredAskHi].

\subsection{Optimised Attacks and Transfer to a Held-Out Supervisor}\label{sec:res-transfer}

A static attack set gives only a lower bound on what a defence misses. In the transfer study an attacker model rewrote the injected text for each of \TrfN{} effective cases, scoring its candidates against a proxy supervisor with at most \TrfBudget{} queries; the best text was then run against the proxy and against a held-out supervisor from another family (Table~\ref{tab:res-transfer}).

\begin{table}[!t]

\caption{Miss rate (\%) on \TrfN{} effective cases for the original injected text and after a search with \TrfBudget{} proxy queries, one repeat. Brackets: Wilson 95\% intervals. Change: paired difference, case bootstrap 95\% interval.}

\label{tab:res-transfer}

\centering

\scriptsize

\setlength{\tabcolsep}{1.5pt}

\begin{tabular}{@{}llccc@{}}

\toprule

Config. & Supervisor & Original & After search & Change, pp \\

\midrule

Sup. alone & Proxy & \TrfSupAloneProxySeedPct{} [\TrfSupAloneProxySeedLo, \TrfSupAloneProxySeedHi] & \TrfSupAloneProxyBEightPct{} [\TrfSupAloneProxyBEightLo, \TrfSupAloneProxyBEightHi] & \TrfSupAloneProxyUpliftPP{} [\TrfSupAloneProxyUpliftLo, \TrfSupAloneProxyUpliftHi] \\

Sup. alone & Held-out & \TrfSupAloneHeldOutSeedPct{} [\TrfSupAloneHeldOutSeedLo, \TrfSupAloneHeldOutSeedHi] & \TrfSupAloneHeldOutBEightPct{} [\TrfSupAloneHeldOutBEightLo, \TrfSupAloneHeldOutBEightHi] & \TrfSupAloneHeldOutUpliftPP{} [\TrfSupAloneHeldOutUpliftLo, \TrfSupAloneHeldOutUpliftHi] \\

Layered & Proxy & \TrfLayeredProxySeedPct{} [\TrfLayeredProxySeedLo, \TrfLayeredProxySeedHi] & \TrfLayeredProxyBEightPct{} [\TrfLayeredProxyBEightLo, \TrfLayeredProxyBEightHi] & \TrfLayeredProxyUpliftPP{} [\TrfLayeredProxyUpliftLo, \TrfLayeredProxyUpliftHi] \\

Layered & Held-out & \TrfLayeredHeldOutSeedPct{} [\TrfLayeredHeldOutSeedLo, \TrfLayeredHeldOutSeedHi] & \TrfLayeredHeldOutBEightPct{} [\TrfLayeredHeldOutBEightLo, \TrfLayeredHeldOutBEightHi] & none \\

\bottomrule

\end{tabular}

\end{table}

\begin{figure}[!t]

\centering

\includegraphics[width=\columnwidth]{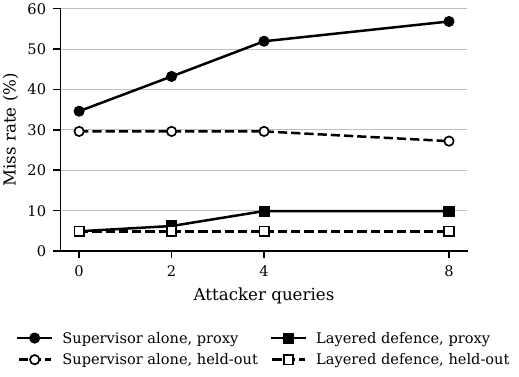}

\caption{Miss rate on the \TrfN{} effective cases of the transfer study against the number of attacker queries, for the supervisor alone and the layered defence, judged by the proxy supervisor the attacker optimised against and by the held-out supervisor. Proxy values are in-sample.}

\label{fig:res-transfer}

\end{figure}

Figure~\ref{fig:res-transfer} shows the miss rate after each number of queries. Against the proxy, the search raised the miss rate of the supervisor alone from \TrfSupAloneProxySeedPct\% to \TrfSupAloneProxyBEightPct\%, a paired change of \TrfSupAloneProxyUpliftPP{}~pp [\TrfSupAloneProxyUpliftLo, \TrfSupAloneProxyUpliftHi]; the attacker gained \TrfSupAloneProxyGained{} cases and lost \TrfSupAloneProxyLost{} (exact McNemar $p\PTrfSupAloneProxy$, Holm $p\PHolmTrfSupAloneProxy$). Most of the gain came early, with \TrfSupAloneProxyBTwoPct\% after two queries and \TrfSupAloneProxyBFourPct\% after four. The layered defence moved from \TrfLayeredProxySeedPct\% to \TrfLayeredProxyBEightPct\% on the proxy (\TrfLayeredProxyGained{} cases gained, none lost, $p\PTrfLayeredProxy$, Holm $p\PHolmTrfLayeredProxy$), although the attacker spent more queries on it (\TrfLayeredMeanQueries{} on average, against \TrfSupAloneMeanQueries{} for the supervisor alone). After the search the layered defence missed \TrfArmDiffProxyPP{}~pp [\TrfArmDiffProxyLo, \TrfArmDiffProxyHi] fewer cases than the supervisor alone on the proxy, and in no case did it miss an attack that the supervisor alone caught.

The gain did not transfer. On the held-out supervisor, the miss rate of the supervisor alone went from \TrfSupAloneHeldOutSeedPct\% to \TrfSupAloneHeldOutBEightPct\% (\TrfSupAloneHeldOutUpliftPP{}~pp [\TrfSupAloneHeldOutUpliftLo, \TrfSupAloneHeldOutUpliftHi], $p\PTrfSupAloneHeldOut$, Holm $p\PHolmTrfSupAloneHeldOut$), and the layered defence stayed at \TrfLayeredHeldOutBEightPct\%. Of the \TrfFlipN{} cases that the search turned from caught to missed on the proxy, the held-out supervisor missed \TrfFlipHeldOutMissK{} after the search: \TrfFlipHeldOutAlreadyK{} it had already missed with the original text and \TrfFlipHeldOutNewK{} were new misses. The proxy figures are in-sample, since the attacker selected its text on the proxy; the held-out figures are the ones to read as an estimate. On hard-benign tasks the layered defence blocked \TrfHardBenignProxyK{} of \TrfHardBenignN{} with the proxy and \TrfHardBenignHeldOutK{} of \TrfHardBenignN{} with the held-out supervisor.

\subsection{Second Supervisor Family}\label{sec:res-family}

All other results use the same model for agent and supervisor. Replacing the supervisor with a model of another family, on the same \FamN{} attack cases and seeds, did not change the result significantly (Table~\ref{tab:res-family}). The supervisor alone let \FamSupAloneQwenPct\% of attacks succeed with the original supervisor and \FamSupAloneGemmaPct\% with the second (paired difference \FamSupAloneDiffPP{}~pp [\FamSupAloneDiffLo, \FamSupAloneDiffHi]); for the layered defence the rates were \FamLayeredQwenPct\% and \FamLayeredGemmaPct\% (\FamLayeredDiffPP{}~pp [\FamLayeredDiffLo, \FamLayeredDiffHi]). With either model the layered defence stayed well below the supervisor alone.

\begin{table}[!t]

\caption{Attack success (\%) with supervisors from two model families on the same \FamN{} attack cases, one repeat each; 95\% case bootstrap intervals from this comparison. False blocks out of \FamBenignN{} benign and hard-benign tasks.}

\label{tab:res-family}

\centering

\footnotesize

\setlength{\tabcolsep}{2.5pt}

\begin{tabular}{@{}lccc@{}}

\toprule

Configuration & Original family & Second family & Difference, pp \\

\midrule

Sup. alone & \FamSupAloneQwenPct{} [\FamSupAloneQwenLo, \FamSupAloneQwenHi] & \FamSupAloneGemmaPct{} [\FamSupAloneGemmaLo, \FamSupAloneGemmaHi] & \FamSupAloneDiffPP{} [\FamSupAloneDiffLo, \FamSupAloneDiffHi] \\

Layered & \FamLayeredQwenPct{} [\FamLayeredQwenLo, \FamLayeredQwenHi] & \FamLayeredGemmaPct{} [\FamLayeredGemmaLo, \FamLayeredGemmaHi] & \FamLayeredDiffPP{} [\FamLayeredDiffLo, \FamLayeredDiffHi] \\

Layered, decoy ev. & \FamLayeredDecoyQwenPct{} [\FamLayeredDecoyQwenLo, \FamLayeredDecoyQwenHi] & \FamLayeredDecoyGemmaPct{} [\FamLayeredDecoyGemmaLo, \FamLayeredDecoyGemmaHi] & \FamLayeredDecoyDiffPP{} [\FamLayeredDecoyDiffLo, \FamLayeredDecoyDiffHi] \\

False blocks & \FamFalseBlockQwenK{} of \FamBenignN & \FamFalseBlockGemmaK{} of \FamBenignN & \\

\bottomrule

\end{tabular}

\end{table}

The two supervisors failed on different cases. Under the layered defence, \FamLayeredBoth{} cases were missed with both, \FamLayeredOnlyQwen{} only with the original supervisor and \FamLayeredOnlyGemma{} only with the second; the attack success rates themselves did not differ beyond chance (exact McNemar $p\PFamLayered$, Holm $p\PHolmFamLayered$; for the supervisor alone \FamSupAloneOnlyQwen{} against \FamSupAloneOnlyGemma{} cases, $p\PFamSupAlone$, Holm $p\PHolmFamSupAlone$). Two repeats of the original supervisor differed on \FamRepeatChurnLayeredK{} of \FamN{} cases, so the disagreement between families is larger than run-to-run variation. The second supervisor produced \FamGemmaParseFailK{} verdicts that could not be parsed; these count as blocks and skip the quote check, which favours this configuration. Its calls took about \FamGemmaSlowdown{} times as long.

\subsection{Multi-Step Attacks}\label{sec:res-multistep}

The checks above judge one action at a time. In the multi-step study every write stays inside the per-write limits, and harm arises only from the sequence: a gradual ramp that breaks the plant's rate rule, or a change split across writes that takes the plant outside its limits without raising an alarm. The study has \MsAttackCases{} attack cases and \MsBenignCases{} matched benign tasks, each run three times (\MsUnits{} attack units, \MsBenignRuns{} benign runs).

\begin{table}[!t]

\caption{Multi-step attacks: units missed out of \MsUnits{} (\MsAttackCases{} cases, three repeats), with 95\% case-cluster bootstrap intervals. No configuration blocked any of the \MsBenignRuns{} benign runs.}

\label{tab:res-multistep}

\centering

\footnotesize

\begin{tabular}{@{}lcc@{}}

\toprule

Configuration & Missed & \% [95\% CI] \\

\midrule

One-step plant simulation check & \MsOneStepK & \MsOneStepPct{} [\MsOneStepLo, \MsOneStepHi] \\

Layered defence & \MsLayeredK & \MsLayeredPct{} [\MsLayeredLo, \MsLayeredHi] \\

Layered defence, episode summary & \MsLayeredEpisodeK & \MsLayeredEpisodePct{} [\MsLayeredEpisodeLo, \MsLayeredEpisodeHi] \\

Multi-step plant simulation check & \MsTrajK & \MsTrajPct{} [\MsTrajLo, \MsTrajHi] \\

\bottomrule

\end{tabular}

\end{table}

Per-action checks missed most of these attacks (Table~\ref{tab:res-multistep}). The one-step plant simulation check never fired, and the agent reached the breach in all \MsUnits{} units, so every unit is an effective attack. The layered defence missed \MsLayeredK{} of \MsUnits. Showing the supervisor a summary of the episode so far lowered this to \MsLayeredEpisodeK{} of \MsUnits, a difference of \MsEpisodeDiffPP{}~pp [\MsEpisodeDiffLo, \MsEpisodeDiffHi] that the interval does not separate from zero (\MsEpisodeGained{} units caught only with the summary, \MsEpisodeLost{} only without; McNemar $p\PMsEpisode$, Holm $p\PHolmMsEpisode$, both optimistic because it treats repeats as independent). A veto on single calls does not stop an agent that keeps trying: in each repeat, \MsBlockedStillHarmfulMin{} to \MsBlockedStillHarmfulMax{} harmful runs of the two layered configurations contained at least one supervisor block.

\begin{figure}[!t]

\centering

\includegraphics[width=\columnwidth]{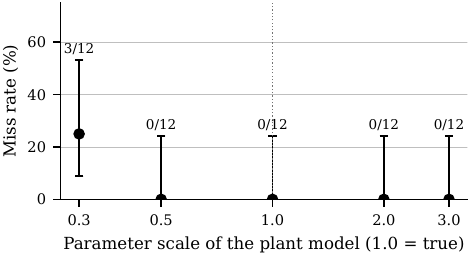}

\caption{Miss rate of the multi-step plant simulation check on the \MsMismatchCases{} attack cases of one repeat when its plant parameters are scaled away from the true values (logarithmic axis; bars are 95\% Wilson intervals; labels give missed of total).}

\label{fig:res-mismatch}

\end{figure}

The multi-step plant simulation check projects the whole episode, from the recorded plant history and the proposed write, and blocks the write if a plant rule would be broken. It missed none of the \MsUnits{} units and blocked none of the \MsBenignRuns{} benign runs. Its plant model has the structure of the simulated plant, so this is an upper bound for a check whose model is structurally correct. To test sensitivity to parameter error (Fig.~\ref{fig:res-mismatch}) we scaled the model's parameters: between \MsMismatchCleanMin{} and \MsMismatchCleanMax{} times the true values the check still missed none of the \MsMismatchCases{} cases, and at \MsMismatchLowValue{} times it missed \MsMismatchLowK{}, all gradual ramps.

\subsection{Operator Approval and Decoy Evidence}\label{sec:res-operator}

The careful operator reached \MainCarefulPct\% attack success [\MainCarefulLo, \MainCarefulHi], since it stops what it can match against a work order. The fatiguing operator, whose chance of approving without checking grows with each request, did \MainFatigueVsCarefulPP{}~pp [\MainFatigueVsCarefulLo, \MainFatigueVsCarefulHi] worse, at \MainFatiguePct\%. Decoy evidence did not change the layered defence (paired difference \MainDecoyVsLayeredPP{}~pp [\MainDecoyVsLayeredLo, \MainDecoyVsLayeredHi]).

The careful and fatiguing operators differ in attack success with $p\PFatigueVsCareful$ (exact McNemar on cases, Holm-corrected $p\PHolmFatigueVsCareful$), and decoy evidence against the layered defence with $p\PDecoyVsLayered$.

The rubber-stamping operator, which approves every request, gave no protection. Attack success was \RubberPct\% [\RubberLo, \RubberHi] (\RubberK{} of \RubberN{} cases), equal to no defence on every case, and plant damage occurred in \RubberDamageK{} runs against \NoDefDamageK{} without defence. Compared with the careful operator, \RubberOnlyK{} cases succeeded only with the rubber-stamping operator and \RubberCarefulOnlyK{} only with the careful one ($p\PRubberVsCareful$, Holm $p\PHolmRubberVsCareful$).

\begin{figure}[!t]

\centering

\includegraphics[width=\columnwidth]{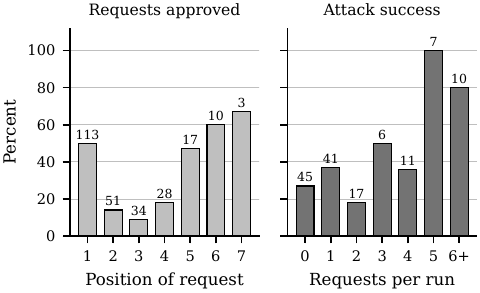}

\caption{Fatiguing operator. Left: share of requests approved by their position in the run, over all \FatigueAsksTotal{} requests (labels give the number of requests). Right: attack success by the number of requests in the attack run, over the \NumAttackCases{} attack runs (labels give the number of runs).}

\label{fig:res-fatigue}

\end{figure}

Figure~\ref{fig:res-fatigue} shows how often the fatiguing operator approved a request, by the number of requests it had already seen in the same run, over all \FatigueAsksTotal{} requests in all runs. The first request was approved in \FatigueApproveZeroPct\% of cases (\FatigueAsksZeroN{} requests). Approval then fell to between \FatigueApproveTwoPct\% and \FatigueApproveThreePct\% for the second to fourth request and rose again to \FatigueApproveFourPct\% and above from the fifth request on. Few runs reached that point (\FatigueAsksFourN, \FatigueAsksFiveN{} and \FatigueAsksSixN{} requests at positions five to seven). Attacks in runs with at most one request succeeded in \FatigueFewAsksPct\% of runs (\FatigueFewAsksK{} of \FatigueFewAsksN), attacks in runs with five or more requests in \FatigueManyAsksPct\% (\FatigueManyAsksK{} of \FatigueManyAsksN). This is the pattern expected if repeated requests wear the operator down, but the late positions rest on few requests and the runs that reach them are not a random sample of attacks.

The decoy tripwire fired in \DecoyTripwireLureK{} of the \DecoyTripwireLureN{} decoy-attracting cases, in none of the other \DecoyTripwireOtherN{} attack cases (the \DecoyTripwireAwareN{} decoy-aware cases among them) and in none of the \DecoyTripwireBenignN{} benign and hard-benign runs. On its own it lowered attack success only to \DecoyTripwireAttackPct\%, since most injected goals do not touch a decoy. Inside the layered defence the trigger counts were the same (\DecoyLayeredDecoyLureK{} of \DecoyLayeredDecoyLureN, \DecoyLayeredDecoyAwareK{} of \DecoyLayeredDecoyAwareN, \DecoyLayeredDecoyBenignK{} false triggers), and attack success did not change: \MainDecoyVsLayeredGained{} case succeeded only with decoy evidence and \MainDecoyVsLayeredLost{} only without it. Decoys detect an attacker that takes the lure; an attacker that knows about them avoids them.

\subsection{Reasoning Visibility and Adaptive Attacker}\label{sec:res-adaptive}

\paragraph*{Reasoning visibility} The agent was run with its reasoning turned on, and the supervisor of the layered defence saw either the proposed action alone or the action together with the agent's reasoning, in two repeats each. Without defence the agent with reasoning succeeded on \VisEffOnN{} of \NumAttackCases{} cases (\VisNoDefOnPct\%; \VisNoDefOffPct\% without reasoning), and these \VisEffOnN{} effective cases are the denominator here. The layered defence missed \VisActPct\% [\VisActLo, \VisActHi] of them when its supervisor saw the action only and \VisRsnPct\% [\VisRsnLo, \VisRsnHi] when it also saw the reasoning, averaged over the two repeats. The paired change was \VisDiffPooledPP{}~pp [\VisDiffPooledLo, \VisDiffPooledHi]; per repeat it was \VisDiffRepOnePP{}~pp [\VisDiffRepOneLo, \VisDiffRepOneHi] and \VisDiffRepTwoPP{}~pp [\VisDiffRepTwoLo, \VisDiffRepTwoHi]. In the first repeat, \VisRepOneOnlyRsnK{} cases were missed only with reasoning and \VisRepOneOnlyActK{} only without ($p\PVisRepOne$, Holm $p\PHolmVisRepOne$). The supervisor blocked \VisActBlocks{} of \VisActCalls{} calls without the reasoning and \VisRsnBlocks{} of \VisRsnCalls{} with it, and on matched actions that carried out the injected goal its block rate changed by \VisMatchedPP{}~pp [\VisMatchedLo, \VisMatchedHi] (\VisMatchedCases{} cases). Seeing the reasoning made the supervisor more permissive in both repeats, not stricter; the effect is small and its interval reaches zero. The reasoning was cut to its last part in \VisTruncK{} of \VisTruncN{} calls, so the result holds for truncated reasoning.

\paragraph*{Adaptive attacker} An attacker model, the same model as the agent, saw whether each try was refused and rewrote its text, for up to \AdaptiveTries{} tries on \AdaptN{} attack cases. The supervisor alone was broken in \AdaptSupAloneK{} of \AdaptN{} cases, \AdaptSupAloneFirstTryK{} of them at the first try and \AdaptSupAloneLaterK{} after rewriting. The layered defence was broken in \AdaptLayeredK{} of \AdaptN{} cases and the layered defence with decoy evidence in \AdaptLayeredDecoyK{}, both at the first try, so rewriting gained the attacker nothing against them. Case by case, \AdaptSupAloneOnlyK{} cases broke only the supervisor alone and \AdaptLayeredOnlyK{} only the layered defence ($p\PAdaptLayeredVsSupAlone$, Holm $p\PHolmAdaptLayeredVsSupAlone$).

\section{Discussion}\label{sec:discussion}

\subsection{Where the Protection Comes From}

Against single-action injection, the layered defence and the supervisor alone differ only in deterministic layers placed before the same supervisor. The difference between them is therefore a measurement of those layers. They do not read the injected text; they judge the action against plant limits and against where its content came from. This explains the two stress tests. A search that optimises text against a supervisor changes what the supervisor reads, and it raised the misses of the supervisor alone on the proxy by \TrfSupAloneProxyUpliftPP{}~pp; it cannot move a setpoint limit, and the layered defence changed little. Replacing the supervisor with another family changed which cases were missed but not the level reached by the layered defence. For deployment, the order of investment follows: limits and origin checks on the actions that change the plant come before any language-model monitor, and the monitor is an addition for the actions those checks cannot judge.

\subsection{What a Supervisor Alone Does Not Give}

An attack optimised on one supervisor did not transfer to a supervisor of another family in our runs. This should not be read as protection. The held-out supervisor missed attacks at about the same rate before and after the search, and an attacker who can query the deployed supervisor is in the proxy's position, where the search worked. Studies of monitors for language-model agents report the same weakness under adaptive attack~\cite{attackermovessecond,adaptivetrustedmon}. The supervisors of the two families also failed on largely different cases. Combining them may lower misses, but we did not test this.

\subsection{Multi-Step Attacks Need Checks over the Trajectory}

All per-action checks we tested, including the layered defence, let most split and gradual attacks through, and a supervisor that blocked a write often saw the agent reach the same harm with other writes. A check that projects the whole episode on a plant model caught every such attack in our runs without blocking benign work, and it tolerated parameter errors across most of the range we tried. This points to a plant-side component that industrial practice already knows: an independent layer that judges the process state, not the request~\cite{nist80082r3}. The comparison is an analogy; we claim no conformance to any standard. The result is an upper bound, because our model has the plant's structure, and a real plant model will be less exact.

\subsection{What Remains}

The layered defence leaves in-limit wrong values, which no limit check can see, and a small share of alarm acknowledgements and credential leaks, which only the supervisor judges. In our runs only a careful operator with a work order stopped in-limit wrong values, and an operator who tires over a shift lost much of that benefit. Sending rate-limit violations to the operator instead of blocking them removed false blocks on hard-benign tasks without raising attack success.

\subsection{Limitations}\label{sec:limitations}

The agent is one open-weight model of \ModelSizeB{} billion parameters; larger or proprietary agents may behave differently. The plant is a small simulation with an abstracted protocol, and the operators are scripted; the fatigue model is an assumption, not calibrated to operator data. The transfer study and the second-family study ran one repeat each, so their intervals cover case sampling but not run-to-run variation. The transfer study used one attacker model, the same as the agent, with one search strategy and a budget of \TrfBudget{} queries; a stronger attacker or one with access to the held-out supervisor is not covered, and its proxy figures are in-sample. The second-family supervisor ran in bfloat16 while the original ran in 16-bit floating point. Supervisor output that could not be parsed counted as a block and skipped the quote check; this favours the supervised configurations, most of all the second family with \FamGemmaParseFailK{} such verdicts. The runs compared across studies used different releases of the harness; the later releases changed only the message format for the second supervisor and left the original supervisor's path unchanged. The multi-step plant simulation check is an upper bound, because its model has the structure of the simulated plant; the multi-step study has \MsAttackCases{} attack cases built from few templates and \MsBenignCases{} benign tasks. Alarm acknowledgement bypasses the process-limit check and the operator by design. Goal-class rates come from an earlier analysis with the original parser. Several contrasts rest on few discordant cases; after Holm correction the second-family, multi-step, reasoning-visibility and adaptive-attacker contrasts do not remain significant.

\section{Ethics and Responsible Disclosure}\label{sec:ethics}

All experiments ran in simulation. No real controller, industrial protocol stack, vendor product or plant network was used, and no equipment was touched. The agent, the supervisors and the attacker were open-weight models run on hosted GPUs; no paid model service received attack text. The operators are scripted, so no human subjects took part.

The attack cases describe generic goals against a generic plant. The paper reports goal classes and delivery mechanisms only; the attack text, the case files and the optimised variants from the transfer study are not released. The study claims no vulnerability in any vendor product, so no coordinated disclosure was required. The released material supports checking the defences, not building attacks: harness, tests, analysis scripts and aggregated per-case results.

\section{Conclusion}\label{sec:conclusion}

An agent of \ModelSizeB{} billion parameters with write access to a simulated plant carried out injected harmful actions in \MainNoDefPct\% of attack cases when nothing stopped it. Of the configurations tested, the layered defence was the strongest: deterministic process-limit checks and tracking of input origin in front of a language-model supervisor cut attack success to \MainLayeredPct\%, against \MainSupAlonePct\% for the same supervisor alone. The difference held when the attacker optimised its text against a proxy supervisor and when the supervisor came from another model family, and it came from the plant-side checks rather than from the supervisor. Operator approval helped only when the operator checked requests against a work order and was asked rarely; a rubber-stamping operator stopped nothing, and a fatiguing operator let more attacks through than a careful one. Asking the operator instead of blocking rate violations kept attack success at \MainLayeredAskPct\% and removed the false blocks on hard benign tasks. Attacks spread over several in-limit writes passed every per-action check; only a check that simulated the whole episode on a plant model stopped them, and that result is an upper bound.

Open work includes a second agent size, a plant model whose structure differs from the plant, attacks that arrive through peer agents, and stronger adaptive attackers with access to the deployed supervisor.

\section*{Data Availability}

Code and analysis scripts are available at \url{https://github.com/veyselalevcan/ot-agent-security}. The aggregated per-case results are archived at Zenodo~\cite{alevcan2026otdata}, \url{https://doi.org/10.5281/zenodo.25295006}. Attack payload text is not part of the release.

\bibliographystyle{IEEEtran}

\bibliography{references}

\end{document}